\documentclass[letterpaper,12pt]{article}
\usepackage[T1]{fontenc}
\usepackage{geometry}
\usepackage{setspace}

\usepackage[normalem]{ulem}
\usepackage{amsmath}
\usepackage{amssymb}
\usepackage{mathtools}
\usepackage{times}
\usepackage{graphicx}
\usepackage[dvipsnames,x11names]{xcolor}
\usepackage{float}
\usepackage{placeins}
\newfloat{scheme}{htbp}{los}
\floatname{scheme}{Scheme}
\floatname{chart}{Chart}
\newfloat{graph}{htbp}{loh}
\newcommand*{\figref}[1]{\hyperref[{#1}]{Figure~\ref*{#1}}}
\usepackage[articletitle=true,maxauthors=0,doi=false,super=true]{achemso}
\newcommand{\printbibliography}{\bibliography{references}}
\usepackage[hidelinks]{hyperref}
\usepackage{orcidlink}
\def\MarkKang{1}
\ifdefined\MarkRevision
  \providecommand{\MarkKang}{1}
  \definecolor{revisionteal}{RGB}{0,105,89}
  \newcommand{\revision}[1]{{\color{revisionteal}#1}}
\else
  \newcommand{\revision}[1]{#1}
\fi
\ifdefined\MarkKang
  
\else
  
\fi
\usepackage{authblk}
\author[1]{Christopher Kang\,\orcidlink{0000-0002-9245-8101}\textsuperscript{*}}
\author[1]{Alyson Shoji}
\author[1]{Corey E. Febo\,\orcidlink{0000-0001-8872-5433}}
\author[2]{Marlo Zorman}
\author[3]{Radu A. Talmazan~\orcidlink{0000-0001-6678-7801}}
\author[3,4,5,6,7]{Christophe Chipot\,\orcidlink{0000-0002-9122-1698}}
\author[1]{Carol K. Hall\,\orcidlink{0000-0002-7425-587X}}
\author[1]{Jim Pfaendtner\,\orcidlink{0000-0001-6727-2957}}
\affil[1]{Department of Chemical and Biomolecular Engineering, North Carolina State University, Raleigh, North Carolina 27695, USA}
\affil[2]{Department of Chemical Engineering, University of Washington, Seattle, WA, USA}
\affil[3]{Laboratoire de Physique et Chimie Th\'eoriques, Unit\'e Mixte de Recherche n\textsuperscript{o}7019, Universit\'e de Lorraine, 54506 Vand\oe uvre-l\`es-Nancy Cedex, France}
\affil[4]{Theoretical and Computational Biophysics Group, Beckman Institute, University of Illinois at Urbana-Champaign, Urbana, Illinois 61801, USA}
\affil[5]{Department of Physics, University of Illinois at Urbana-Champaign, Urbana, Illinois 61801, USA}
\affil[6]{Department of Biochemistry and Molecular Biology, The University of Chicago, Chicago, Illinois 60637, USA}
\affil[7]{Department of Chemistry, The University of Hawai`i at M\={a}noa, Honolulu, Hawaii 96822, USA}

\title{Beyond the Grid: FK-eABF across Dimensions and Coordinates}
\date{\textsuperscript{*}Email: cakang@ncsu.edu}

\begin{document}

\maketitle

\begin{abstract}
In extended-system adaptive biasing force (eABF) calculations, the mean-force histogram grows exponentially with the number of collective variables (CVs). The force-kernel reformulation, FK-eABF, stores local running-average forces in a sparse set of kernels, but its original bias grid limited calculations to three CVs in practice. Our GROMACS/PLUMED and NAMD/Colvars implementations eliminate this grid by evaluating the bias directly from neighboring kernels. For an analytical model, a neural network fitted to free-energy gradients at kernel centers reconstructed the six-dimensional surface with a root-mean-square error of 1.48~kJ\,mol$^{-1}$. For alanine tripeptide, biasing all six backbone dihedrals reproduced the three-dimensional $\boldsymbol\phi$ landscape from independent simulations with a root-mean-square deviation below $k_{\rm B}T$. After 250~ns, six-dimensional FK-eABF used approximately 1~GB of memory, whereas even coarse grids for well-tempered metadynamics-eABF (WTM-eABF) would require 295~GB. Jointly biasing an alchemical parameter and a slow torsion yielded an ibuprofen hydration free energy in agreement with WTM-e/$\lambda$ABF and experiment. For pentaleucine (Leu$_5$), pooling kernels across overlapping strata recovered the free energy of bilayer permeation as a function of insertion depth and backbone radius of gyration. FK-eABF also resolved the argon nucleation barrier as a function of droplet size and free-energy profiles along two distinct chignolin folding paths. Under the conditions tested, FK-eABF converged in less simulation time than the comparison methods for alanine tripeptide, ibuprofen hydration and argon nucleation, whereas relative performance for chignolin depended on the path. These benchmarks establish FK-eABF as a practical method for multidimensional free-energy calculations across geometrical, path and alchemical coordinates.

\end{abstract}

\section{Introduction}

Free-energy calculations along collective variables (CVs), geometrical or alchemical, are applied to problems as different as conformational equilibria, nucleation, solvation, membrane permeation and folding.\cite{chipot2007free,Henin2022,kang2026permeation} When several molecular motions are coupled, a joint free-energy surface allows one to examine their correlations and recover free-energy profiles along individual coordinates or subsets of them. The number and choice of CVs that can be biased together, however, depend on both the sampling requirements and the cost of representing the bias. Since its introduction, the adaptive biasing force (ABF) method\cite{Darve2001} has been extended by removing, one at a time, the constraints on how the mean force along the CVs is estimated and used.\cite{comer2015adaptive} In the extended-system formulation (eABF), each geometrical CV is coupled to a separate auxiliary variable by a harmonic spring. Computing the bias on the auxiliary variables from the spring forces requires neither second derivatives of the CVs with respect to atomic coordinates nor mutually orthogonal CV gradients.\cite{lesage2017,fu2016} The corrected $z$-averaged restraint (CZAR) estimator recovers the free energy from the mean spring force at each CV value and the biased distribution of the CVs.\cite{lesage2017} Metadynamics or on-the-fly probability enhanced sampling (OPES)\cite{invernizzi_rethinking_2020} layered on eABF then accelerated exploration without changing this estimator,\cite{fu2018,fu2019,hulm2025combining} and alchemical and other non-geometrical coordinates were brought into the same framework.\cite{lagardere2024lambda,zhou2026} The mean force itself, however, was still accumulated in histogram bins on a grid.

Force-kernel eABF (FK-eABF) replaced the histogram with a sparse population of kernels that store local running-mean forces, which removes the minimum count per bin and gives smooth estimates from sparse data.\cite{kang2026force} FK-eABF was tested along two or three geometrical CVs, from the M\"uller--Brown potential and alanine di- and tripeptide to the DFG flip of Abl1 kinase and the ring closure of butadiene in \textit{ab initio} molecular dynamics. Its implementation, however, still evaluated the mean force and an optional density-based exploration force on a Cartesian grid and interpolated them to the extended variable, and the exponential growth of this grid limited its practical use to three CVs. Other methods handle more CVs without a full grid. The generalized ABF method (gABF), its extended-system form (egABF) and parallel-bias metadynamics give each CV its own one-dimensional bias,\cite{chipot2011enhanced,zhao2017extended,pfaendtner2015efficient} whereas OPES builds its bias from a compressed set of kernels in the joint space of the CVs, the compression framework that FK-eABF also uses.\cite{invernizzi_rethinking_2020,kang2026force} Neural networks trained on mean forces have also represented free energies in many dimensions.\cite{schneider2017stochastic,zhang2018reinforced} The original study left two questions unanswered.\cite{kang2026force} How accurately and at what cost can FK-eABF recover a joint free-energy surface and its marginals as the number of biased CVs increases? How broadly can the force-kernel representation accommodate different types of coordinates, including combinations of geometrical and alchemical CVs?

Here, we remove the bias grid by evaluating the mean force and the exploration force directly from neighboring kernels. Storage then follows the sampled region, while the force-kernel representation and the CZAR identity remain unchanged. Using a family of analytical models, we examine how dimensionality affects the precision of the local mean-force estimates and the accuracy of the free-energy surfaces reconstructed from them using a neural network. At fixed sample size, the accuracy of the one-dimensional marginals proves considerably less sensitive to dimensionality than that of the full surface. We then bias all six backbone dihedrals of alanine tripeptide jointly and quantify the additional sampling, memory and computational costs associated with each CV. Since a free-energy estimate can change little over time yet still differ from an independent reference,\cite{kang2026convergence} we assess convergence against separate three-dimensional simulations. From the six-dimensional surface, FK-eABF recovers both the three-dimensional $\boldsymbol\phi$ landscape and the relative free energies of the eight $\boldsymbol\psi$ basins.

We next examine the applicability of force kernels across different types of coordinates. Building on $\lambda$-ABF\cite{lagardere2024lambda} and $x$ABF,\cite{zhou2026} we apply the FK-$x$ABF formulation proposed in our earlier work\cite{kang2026force} to the hydration of ibuprofen. Jointly biasing an alchemical coupling parameter and a slow torsion yields a hydration free energy in agreement with experiment.\cite{geballe2010sampl2} For permeation of pentaleucine through a lipid bilayer, we pool kernels from overlapping strata to reconstruct the joint free energy of insertion depth and backbone radius of gyration. We further assess FK-eABF along a collective measure of droplet size in argon nucleation\cite{bal2021nucleation} and along two distinct folding paths of chignolin.\cite{talmazan2026adaptive} Together, these applications establish the versatility of force kernels for free-energy calculations across dimensions and coordinates.

\section{Theoretical Basis}

\paragraph{\textbf{Extended-system adaptive biasing force.}}
FK-eABF builds on eABF.\cite{lesage2017,fu2016} We restate only what the gridless formulation requires and refer to the first paper for the full construction.\cite{kang2026force} A $d$-dimensional fictitious (extended) variable $\boldsymbol{\lambda}$ is harmonically coupled to the CVs, $\mathbf z=\boldsymbol{\xi}(\mathbf q)$, through the extended potential
\begin{equation}
V_{\rm ext}(\mathbf q,\boldsymbol{\lambda}) = V(\mathbf q) + \sum_{i=1}^{d}\frac{\kappa_i}{2}\,(z_i-\lambda_i)^2 ,
\label{eq:vext}
\end{equation}
and evolves under Langevin dynamics at temperature $T$. The negative of the running estimate of the mean spring force, $-\langle\kappa_i(z_i-\lambda_i)\rangle_{\boldsymbol{\lambda}}$, is applied to $\boldsymbol{\lambda}$ as a biasing force that flattens the extended free energy. The physical coordinates feel this bias only through the springs, and the physical free energy $A(\mathbf z)$ is recovered with the CZAR estimator,\cite{lesage2017}
\begin{equation}
\frac{\partial A}{\partial z_i} = -\bigl\langle\kappa_i(z_i-\lambda_i)\bigr\rangle_{\mathbf z} - k_{\rm B}T\,\frac{\partial}{\partial z_i}\ln\tilde{\rho}(\mathbf z),
\label{eq:czar}
\end{equation}
where $\tilde{\rho}(\mathbf z)$ is the biased marginal density. For the systems simulated at constant pressure, the same expressions give the Gibbs free energy, denoted $G$. The bias forces described below act on $\boldsymbol{\lambda}$ alone.

\paragraph{\textbf{Force kernels.}}
The mean forces are stored in two compressed populations of Gaussian kernels rather than in histograms. The $\boldsymbol{\lambda}$-kernels, in the space of the extended variable, define the bias, whereas the $\mathbf z$-kernels, in CV space, enter the CZAR estimator. Each spring-force sample $\kappa_i(z_i-\lambda_i)$ is added to both kernel populations. A kernel $k$ stores a center $\mathbf c_k$, a kernel-averaged force $\boldsymbol{\mu}_k$, a bandwidth $\boldsymbol{\sigma}_k$ and a sample count $N_k$, and contributes through the Gaussian window $G_k$ with weight $\alpha_kN_k$,
\begin{equation}
G_k(\mathbf s)=\exp\!\left[-\frac12\sum_{i=1}^{d}\frac{(s_i-c_{k,i})^2}{\sigma_{k,i}^2}\right],
\qquad
\alpha_k=\prod_{j=1}^{d}\frac{\sigma_{0,j}}{\sigma_{k,j}},
\label{eq:gaussian}
\end{equation}
where $\mathbf s$ is an evaluation point ($\boldsymbol{\lambda}$ or $\mathbf z$), $\boldsymbol{\sigma}_0$ is the initial bandwidth, and $\alpha_k$ restores the relative normalization of kernels of different width. Here, $\sigma_{k,i}$ denotes the Gaussian standard deviation. The equivalent width in the notation of the first paper is $\sigma_{\rm here}=\sqrt{2}\,\sigma_{\rm original}$. Differences along periodic coordinates are taken modulo their period.
Samples are merged using the global bandwidth $\boldsymbol{\sigma}_{\rm global}$, which contracts according to Silverman's rule\cite{silverman1986density} down to the specified floor $\boldsymbol{\sigma}_{\rm min}$. The floor is a resolution parameter and need not equal the thermal spring width $\sqrt{k_{\rm B}T/\kappa_i}$. Bandwidth updates occur when the applied field is refreshed (see below). All $\boldsymbol{\lambda}$-kernels share $\boldsymbol{\sigma}_{\rm global}$, so $\alpha_k$ cancels from the bias estimate, while the $\mathbf z$-kernels retain individual bandwidths.

\paragraph{\textbf{Gridless bias force.}}
The first paper evaluated the bias on the nodes of a Cartesian grid and interpolated it to $\boldsymbol{\lambda}$. Here, the Nadaraya--Watson estimate\cite{nadaraya1964estimating,watson1964smooth} of the mean force is evaluated directly at the instantaneous $\boldsymbol{\lambda}$,
\begin{equation}
\hat g_i(\boldsymbol{\lambda})=
\frac{\displaystyle \sum_{k}\alpha_kN_k\,G^R_k(\boldsymbol{\lambda})\,\mu_{k,i}}
     {\displaystyle \sum_{k}\alpha_kN_k\,G^R_k(\boldsymbol{\lambda})},
\label{eq:nw-lambda}
\end{equation}
and the ABF force is $F_{{\rm ABF},i}=-\hat g_i(\boldsymbol{\lambda})$. We truncate the Gaussian window in eq~\ref{eq:gaussian} at a normalized distance $R=4$ from the kernel center and force-shift it so that both $G^R_k$ and its first derivative vanish at the cutoff. The mean-force estimate is continuous wherever its denominator is nonzero and is set to zero outside the support of all deposited kernels. Only nearby kernels contribute to the sum, so the cost of evaluating the bias depends on their number, the number of CVs and the cost of finding the neighbors. The algorithm adds samples to the kernels every few steps. Between bias updates, a frozen copy of the $\boldsymbol\lambda$-kernels supplies both the ABF force and the exploration force described below. Each update replaces this copy with the current kernel population.

\paragraph{\textbf{Density-based exploration.}}
An optional repulsive force, derived from the Nadaraya--Watson denominator, pushes $\boldsymbol{\lambda}$ out of regions that it has already sampled, through the potential
\begin{equation}
V_{\rm ex}(\boldsymbol{\lambda})=k_{\rm B}T(\gamma-1)\ln\!\left[1+\frac{Z(\boldsymbol{\lambda})}{Z_0}\right],
\qquad
Z(\boldsymbol{\lambda})=\sum_k\alpha_kN_k\,G^R_k(\boldsymbol{\lambda}),
\label{eq:vex}
\end{equation}
where $\gamma\ge1$ controls the exploration strength and $Z_0$ is estimated from the median of $Z$ over kernel centers, updated at each refresh. Its gradient is now evaluated analytically rather than by finite differences on the grid.

\paragraph{\textbf{Free-energy recovery.}}
After the simulation, the $\mathbf z$-kernels provide both terms of the CZAR gradient in eq~\ref{eq:czar}. In low dimensions, we evaluate these terms on a grid used only for analysis. The Nadaraya--Watson average gives the conditional mean spring force, and the sum of the weighted kernel windows gives the biased density. Direct summation in one dimension or Poisson integration in two or three yields the free-energy surface.\cite{Henin2021}
For the synthetic tests in two to six dimensions and for alanine tripeptide in three and six dimensions, we represent the free-energy surface with a neural network.\cite{schneider2017stochastic,zhang2018reinforced} The network takes the sine and cosine of each periodic coordinate as inputs and returns a scalar free energy (Sections~S1.3 and S2.5). At each kernel center $\mathbf c_k$, we fit the derivative of this free energy with respect to coordinate $i$ to the CZAR estimate
\begin{equation}
-\mu_{k,i}-k_{\rm B}T\,\left.\frac{\partial}{\partial z_i}\ln\hat\rho(\mathbf z)\right|_{\mathbf z=\mathbf c_k},
\qquad
\hat\rho(\mathbf z)=\sum_{\ell}\alpha_{\ell}N_{\ell}\,G^R_{\ell}(\mathbf z).
\label{eq:nn-target}
\end{equation}
Using each kernel's own mean spring force $\mu_{k,i}$ avoids averaging the force over neighboring kernels before fitting a smooth surface. We differentiate the kernel sum analytically and weight each squared gradient residual by the sample count~$N_k$. For either reconstruction, the CZAR identity (eq~\ref{eq:czar}) holds when the physical coordinates are at equilibrium conditional on $\boldsymbol\lambda$.\cite{lesage2017} As in conventional eABF and WTM-eABF, the estimated mean-force field in multiple dimensions need not be conservative at finite sampling.\cite{lesage2017,fu2019,Henin2021} Section~S2.3 of the Supporting Information discusses this conditional-equilibrium assumption and distinguishes sampling effects from errors due to finite bandwidth and kernel merging.

\paragraph{\textbf{Alchemical coordinates.}}
\revision{An alchemical coupling parameter evolves as a dynamical variable without a spring.\cite{lagardere2024lambda} Along this axis, each kernel accumulates samples of $-\partial H/\partial\lambda$, where $H$ is the Hamiltonian and $\lambda$ now denotes the alchemical parameter. In a joint calculation the same kernel also stores the spring forces for the geometrical CVs. We use thermodynamic integration along the alchemical coordinate and eq~\ref{eq:czar} along the geometrical coordinates.\cite{lagardere2024lambda,zhou2026}}

\section{Results}

\begin{figure*}[!h]
\centering
\includegraphics[width=\textwidth]{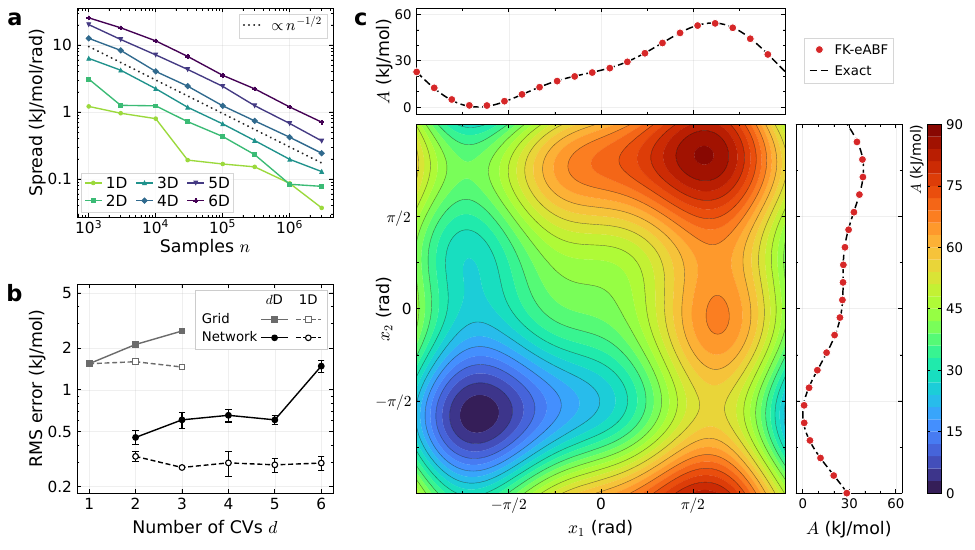}
\caption{\textbf{Local mean forces and free energies in the synthetic test.} (a) Spread of the local mean-force estimates across four independent sample sets of size $n$. The dotted line indicates $n^{-1/2}$ scaling. (b) Root-mean-square errors over the full domain for the $d$-dimensional free energy (solid lines) and its one-dimensional marginals (dashed lines). Squares denote grid integration and circles the network fit. We averaged marginal errors over the $d$ coordinates within each set. Symbols and error bars give the mean and one standard deviation across four sets of $3\times10^6$ samples each. (c) Two-dimensional marginal $A(x_1,x_2)$ from one six-dimensional network fit. Red points above and to the right show the corresponding marginals along $x_1$ and $x_2$, respectively. Dashed lines give the exact profiles. Contours are spaced by 6~kJ\,mol$^{-1}$.}
\label{fig:synthetic}
\end{figure*}

\paragraph{\textbf{Synthetic test of the estimator.}}
To isolate the effect of dimensionality on the estimator, we drew independent samples from a family of analytical free-energy surfaces with one to six periodic coordinates coupled by cosine terms (Section~S2.5, eq~S3). The model provides reference values for the local mean forces, the full surface and its marginals. At a bandwidth of 0.3~rad and $10^5$ samples, the spread of the local mean-force estimates increased by a factor of about 1.8 per added CV (\figref{fig:synthetic}a). Assuming that the spread decreases as $n^{-1/2}$ with sample size $n$, this implies roughly three times as many independent samples per added CV for the same precision (Section~S2.7).

\figref{fig:synthetic}b compares the error in each reconstructed $d$-dimensional surface (solid lines) with the mean error in the $d$ one-dimensional profiles obtained by integrating out the other coordinates (dashed lines). Each reconstruction used $3\times10^6$ samples. In two and three dimensions, fitting the network to the gradient in eq~\ref{eq:nn-target} gave smaller errors for both the surface and its marginals than Poisson integration of the window-averaged gradient from the same kernels. In a control calculation on one two-dimensional sample set, fitting the network to the window-averaged gradient gave nearly the same marginal errors as Poisson integration (Section~S2.8). For the network fits in \figref{fig:synthetic}b, the root-mean-square (RMS) error of the full surface generally increased with dimensionality, from 0.45~kJ\,mol$^{-1}$ in two dimensions to 1.48~kJ\,mol$^{-1}$ in six. The largest increase occurred upon adding the sixth CV, from 0.61 to 1.48~kJ\,mol$^{-1}$. The mean RMS error of the one-dimensional profiles, however, remained between 0.28 and 0.33~kJ\,mol$^{-1}$ throughout. \figref{fig:synthetic}c illustrates the recovery of the two-dimensional free-energy landscape along $x_1$ and $x_2$ from a single six-dimensional fit. The RMS error over this landscape was 0.31~kJ\,mol$^{-1}$, and both one-dimensional profiles closely follow the exact marginals.

\begin{figure*}[!ht]
\centering
\includegraphics[width=\textwidth]{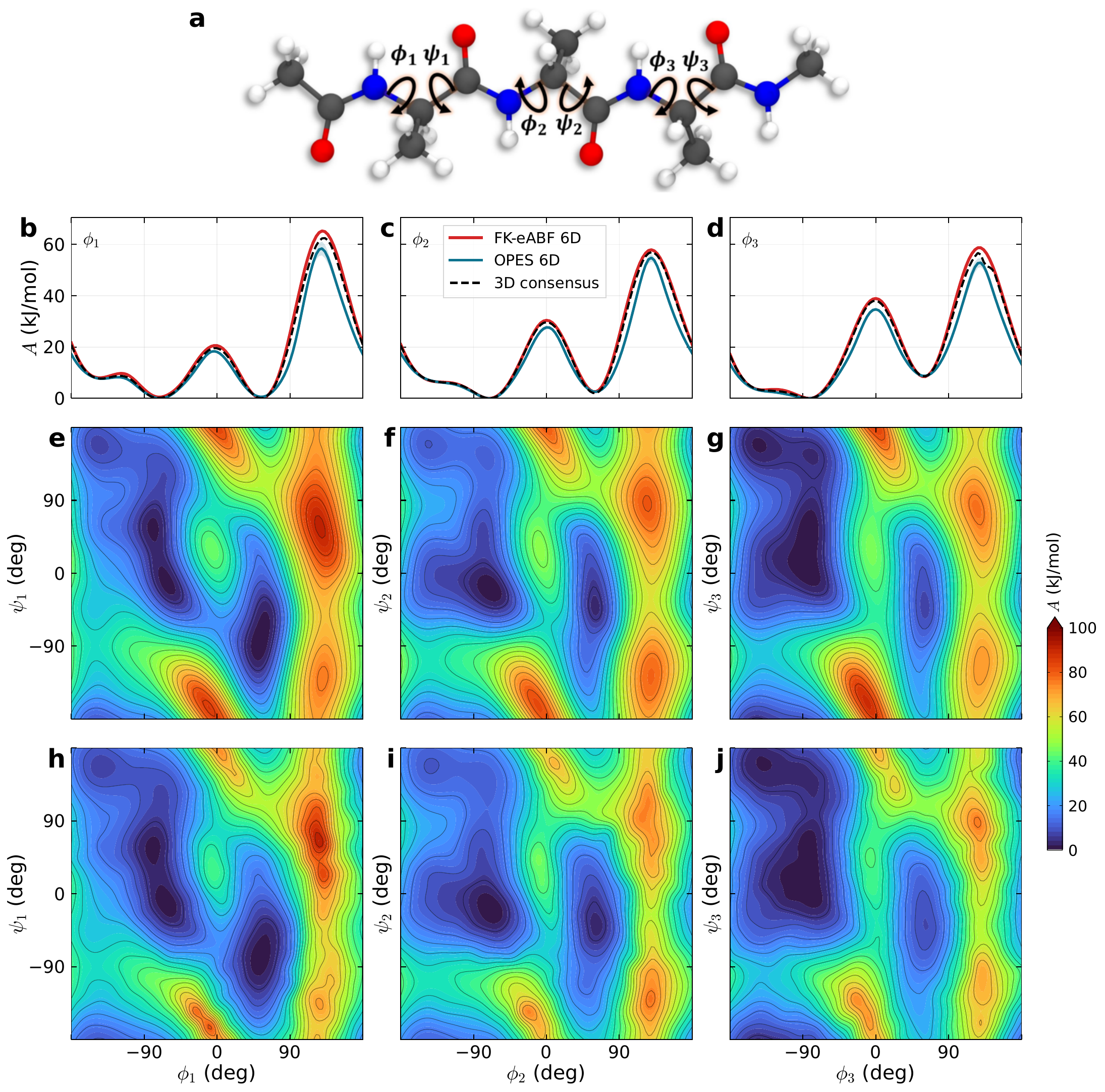}
\caption{\textbf{Marginals of the six-dimensional free energy of alanine tripeptide at 250~ns.} (a) The six biased backbone dihedrals. (b--d) One-dimensional marginals $A(\phi_i)$ from six-dimensional FK-eABF and OPES, and from the three-dimensional consensus. (e--g) Two-dimensional marginals $A(\phi_i,\psi_i)$ from six-dimensional FK-eABF and (h--j) from six-dimensional OPES. FK-eABF and OPES curves and maps are probability-space means over three replicas, and the consensus uses twelve three-dimensional replicas. Bands in (b--d) show one standard deviation.}
\label{fig:ala3}
\end{figure*}

\paragraph{\textbf{Alanine tripeptide in six dimensions.}}
The alanine tripeptide simulations test whether FK-eABF and OPES\cite{invernizzi_rethinking_2020} recover thermodynamic information with comparable accuracy from correlated samples collected under a time-dependent bias. For each method, we biased all six backbone dihedrals in three 250~ns replicas in vacuum to obtain the joint free energy $A(\boldsymbol\phi,\boldsymbol\psi)$ (\figref{fig:ala3}a). Integrating out $\boldsymbol\psi$ should recover the landscape obtained by biasing only the three $\phi$ angles. The populations of the eight $\boldsymbol\psi$ basins provide a second check.
The FK-eABF simulations used $\sigma_0=\sigma_{\rm min}=0.3$~rad, with the network fitted to the gradient in eq~\ref{eq:nn-target}. For each fit, we retained the network weights that minimized the gradient residual at the kernel centers reserved for validation (Section~S1.3 and Table~S2) and obtained the marginals by Boltzmann quadrature within the kernel support. Reweighting the sampled configurations gave the corresponding OPES marginals. To obtain an independent reference for the six-dimensional runs, we repeated the three-dimensional comparison of our first study.\cite{kang2026force} FK-eABF, well-tempered metadynamics (WT-MetaD),\cite{barducci2008} OPES\cite{invernizzi_rethinking_2020} and well-tempered metadynamics-eABF (WTM-eABF)\cite{fu2019} each biased the three $\phi$ angles in three 500~ns replicas. Figure~S1 compares each contributing method with the consensus obtained by averaging the twelve final estimates in probability space.

\FloatBarrier
With $\boldsymbol\psi$ integrated out, both six-dimensional methods reproduce the positions and relative depths of the $\phi$ minima (\figref{fig:ala3}b--d). They also identify the same main basins in the Ramachandran maps (\figref{fig:ala3}e--j and Figure~S2). The largest differences occur in the sparsely sampled barrier regions.
The three-dimensional runs biased only $\boldsymbol\phi$, providing conditional distributions of $\boldsymbol\psi$ at each $\boldsymbol\phi$. Weighting these conditional distributions by the consensus probability of $\boldsymbol\phi$ gives reference free energies for the eight $(\psi_1,\psi_2,\psi_3)$ basins (Section~S1.5). At 250~ns, the six-dimensional FK-eABF estimates, averaged over three replicas and five network fits per replica, agree with the reference to within 0.4~kJ\,mol$^{-1}$ after a constant offset. The largest difference among the twelve reference runs was about 0.6~kJ\,mol$^{-1}$.

\begin{figure*}[!ht]
\centering
\includegraphics[width=\textwidth]{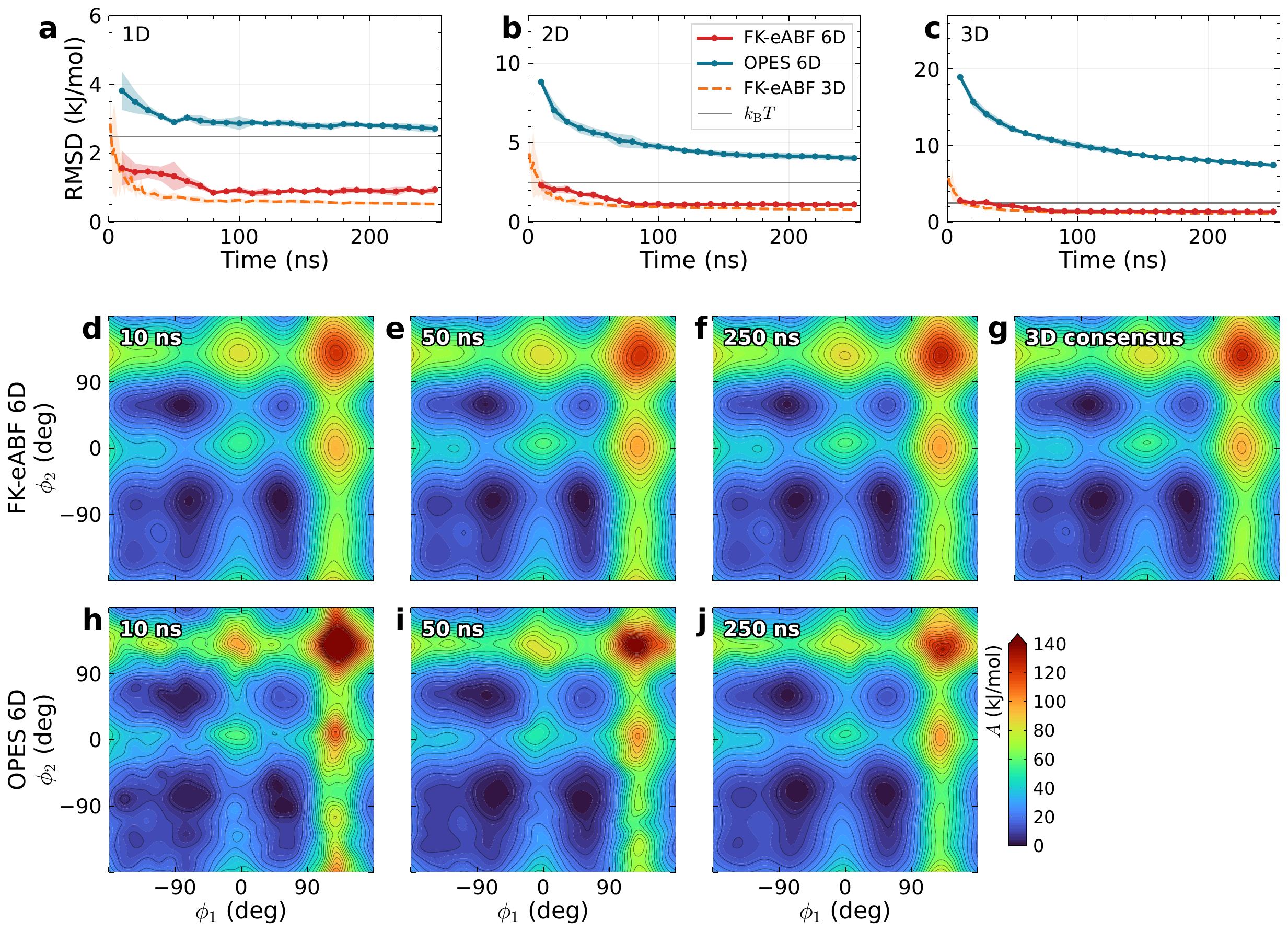}
\caption{\textbf{Convergence of the six-dimensional runs.} \revision{FK-eABF estimates in this figure use one fit per replica.} (a--c) RMSD from the three-dimensional consensus of 6D FK-eABF and 6D OPES and, dashed, of 3D FK-eABF biasing the three $\phi$ angles alone (Figure~S1), for (a) the one-dimensional marginals $A(\phi_i)$, averaged over the three angles, (b) the two-dimensional marginals $A(\phi_i,\phi_j)$, averaged over the three pairs, and (c) the three-dimensional marginal $A(\phi_1,\phi_2,\phi_3)$. Lines show the mean over three replicas, bands one standard deviation and the grey line $k_{\rm B}T$. (d--f) $A(\phi_1,\phi_2)$, one of the three $(\phi_i,\phi_j)$ pairs averaged in (b), from six-dimensional FK-eABF at 10, 50 and 250~ns, (g) the three-dimensional consensus, and (h--j) six-dimensional OPES at the same times.}
\label{fig:ala3conv}
\end{figure*}

We assessed convergence by comparing the one-, two- and three-dimensional $\phi$ marginals from the six-dimensional simulations with the corresponding marginals of the three-dimensional consensus. For each marginal, we calculated the root-mean-square deviation (RMSD) over the entire grid. With one fit per replica, the mean RMSD of six-dimensional FK-eABF stayed below $k_{\rm B}T$ (approximately 2.5~kJ\,mol$^{-1}$) from the first evaluation at 10~ns for the one- and two-angle marginals and from 40~ns for the three-angle landscape (\figref{fig:ala3conv}). Early in the runs, the variation between network fits exceeded that between replicas. Averaging five additional fits per replica in probability space brought the mean three-angle RMSD below $k_{\rm B}T$ at 10~ns as well (Figure~S7). For the single fits used in \figref{fig:ala3conv}, more than half the quadrature nodes within kernel support had a distance-weighted local sample count below one at 10~ns. Taken together, these nodes carried less than 1\% of the Boltzmann weight of each fitted surface (Figure~S5c and Section~S1.6).
At 250~ns, the mean RMSDs for six-dimensional OPES remained above $k_{\rm B}T$ for all three measures over the full grid (Table~S1). The largest differences between FK-eABF and OPES occurred in the barrier regions (\figref{fig:ala3conv}d--j). The difference narrowed at low free energy (Figure~S3). The comparison also depends on the kernel used to reweight OPES, so the RMSDs reflect both sampling and reconstruction (Section~S1.2).

\begin{figure}[!ht]
\centering
\includegraphics[width=3.45in]{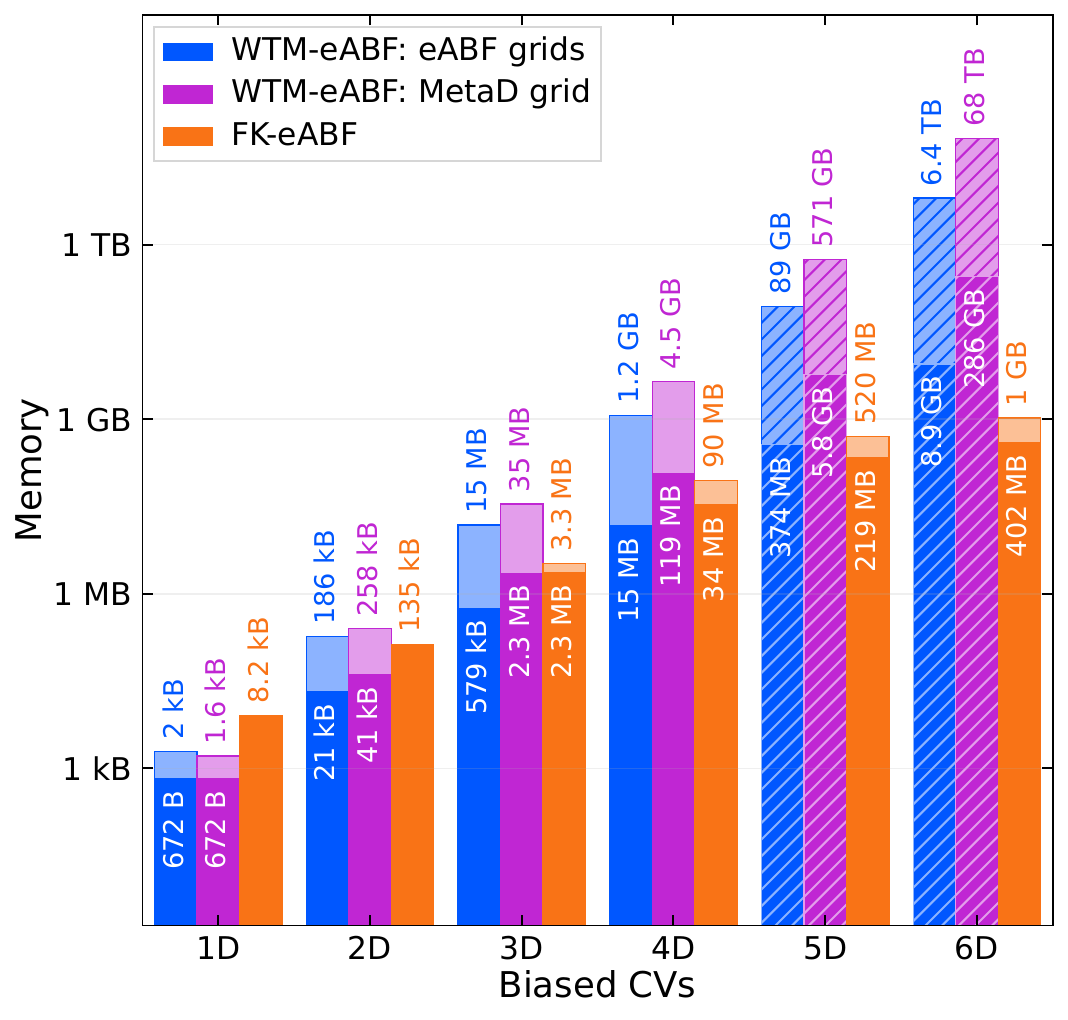}
\caption{\textbf{Memory against the number of biased CVs for alanine tripeptide.} WTM-eABF: calculated size of the two eABF grids and of the metadynamics grid, shown separately, with coarse bins (0.3 and 0.15~rad; dark) and with the bins used in this work (0.1 and 0.06~rad; light), hatched where not run. FK-eABF after 250~ns, mean of three replicas: the calculated kernel arrays (dark) and the measured peak memory minus that of the MD engine, PLUMED and I/O (light, three to six dimensions). 1~MB $=2^{20}$ bytes.}
\label{fig:scaling}
\end{figure}

\paragraph{\textbf{Memory and computational cost.}}
We varied the number of biased dihedrals from one to six in separate runs with the six-dimensional FK-eABF settings. After 250~ns, the six-dimensional runs used 1.0~GB more memory than the one-dimensional runs (\figref{fig:scaling}). Even with coarse bins, the six-dimensional WTM-eABF grids would require 295~GB, 97\% of it for metadynamics.
The six-dimensional FK-eABF runs had about $5.7\times10^5$ $\boldsymbol\lambda$-kernels per replica and the population was still growing. Only kernels within the cutoff around the instantaneous $\boldsymbol\lambda$ contribute to the bias at each step (Figure~S10a,c). In the single-threaded scaling runs, FK-eABF added 150--180~$\mu$s of PLUMED time per step in five and six dimensions (Section~S3.4). In separate tests on four CPU cores per replica, six-dimensional FK-eABF averaged $495\pm41$~ns/day over 5~ns continuations of the 250~ns trajectories (Table~S1).

\FloatBarrier
\begin{figure*}[!ht]
\centering
\includegraphics[width=\textwidth]{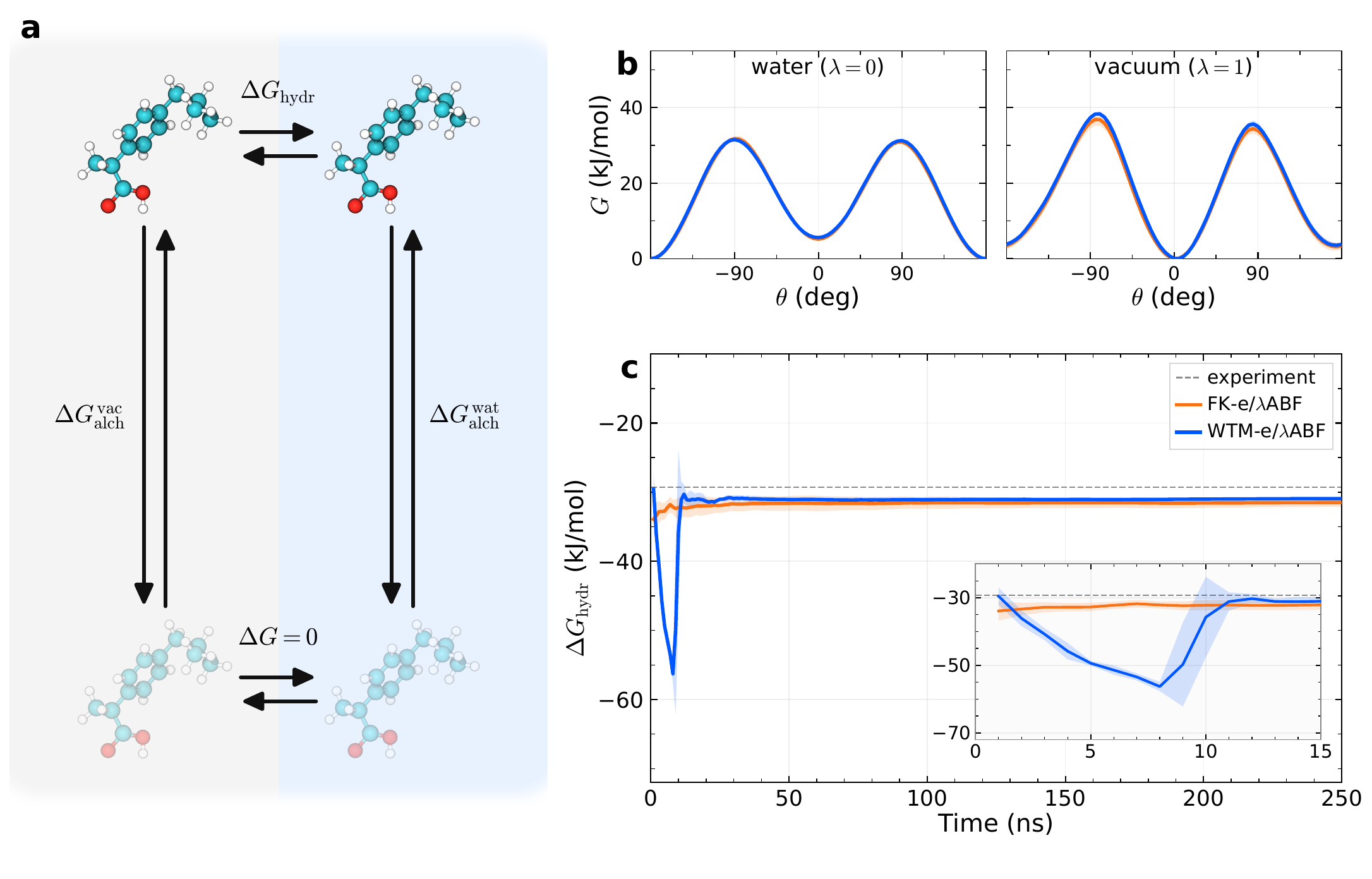}
\caption{\textbf{Hydration free energy of ibuprofen.} (a) Thermodynamic cycle relating $\Delta G_{\rm hydr}$ to the alchemical decoupling free energies in vacuum ($\Delta G_{\rm alch}^{\rm vac}$, grey) and in water ($\Delta G_{\rm alch}^{\rm wat}$, blue). (b) Free energy along $\theta$ in water ($\lambda=0$) and in vacuum ($\lambda=1$, solute decoupled), each replica zeroed at its minimum. (c) $\Delta G_{\rm hydr}$ against simulation time; inset, the first 15~ns. Lines show the mean over six replicas per method, bands one standard deviation and the dashed line in (c) experiment. }
\label{fig:elambda}
\end{figure*}

\paragraph{\textbf{Hydration free energy of ibuprofen.}}
Decoupling ibuprofen from water changes the relative populations of its two carboxyl conformers. We therefore biased the alchemical coupling parameter $\lambda$ and the carboxyl H--O--C=O torsion $\theta$ jointly\cite{klimovich2010predicting,zhou2026} and obtained the hydration free energy, $\Delta G_{\rm hydr}$, from the thermodynamic cycle in \figref{fig:elambda}a. The solute keeps its intramolecular interactions, so $\Delta G_{\rm alch}^{\rm vac}=0$ and $\Delta G_{\rm hydr}=-\Delta G_{\rm alch}^{\rm wat}$. In the NAMD/Colvars implementation, the alchemical parameter $\lambda$ itself serves as the extended variable, as in $\lambda$-ABF.\cite{lagardere2024lambda} We refer to this realization of FK-$x$ABF as FK-e/$\lambda$ABF and to its well-tempered metadynamics counterpart as WTM-e/$\lambda$ABF. Both methods place the torsional minimum near $\theta=\pm180^\circ$ in water and near $\theta=0^\circ$ in vacuum (\figref{fig:elambda}b). The barriers rise from 30.9--31.7~kJ\,mol$^{-1}$ in water to 34.4--38.4~kJ\,mol$^{-1}$ in vacuum. The second minimum lies 5.2--5.6~kJ\,mol$^{-1}$ higher in water and 3.2--3.6~kJ\,mol$^{-1}$ higher in vacuum.
The running estimates of $\Delta G_{\rm hydr}$, averaged over six replicas per method, stayed within $k_{\rm B}T$ (approximately 2.5~kJ\,mol$^{-1}$ at 300~K) of their respective final values from 1~ns for FK-e/$\lambda$ABF and 11~ns for WTM-e/$\lambda$ABF (\figref{fig:elambda}c, inset). Using the mean of all twelve final estimates ($-31.2$~kJ\,mol$^{-1}$) as a common reference gave similar times. At 250~ns, FK-e/$\lambda$ABF gave $-31.5\pm0.6$~kJ\,mol$^{-1}$ and WTM-e/$\lambda$ABF $-30.9\pm0.2$~kJ\,mol$^{-1}$ (mean $\pm$ standard deviation). The experimental value is $-29.3$~kJ\,mol$^{-1}$,\cite{geballe2010sampl2} and Figure~7B of Zhou et al.\ gives approximately $-30.8$~kJ\,mol$^{-1}$.\cite{zhou2026}

\begin{figure*}[!ht]
\centering

\includegraphics[width=\textwidth]{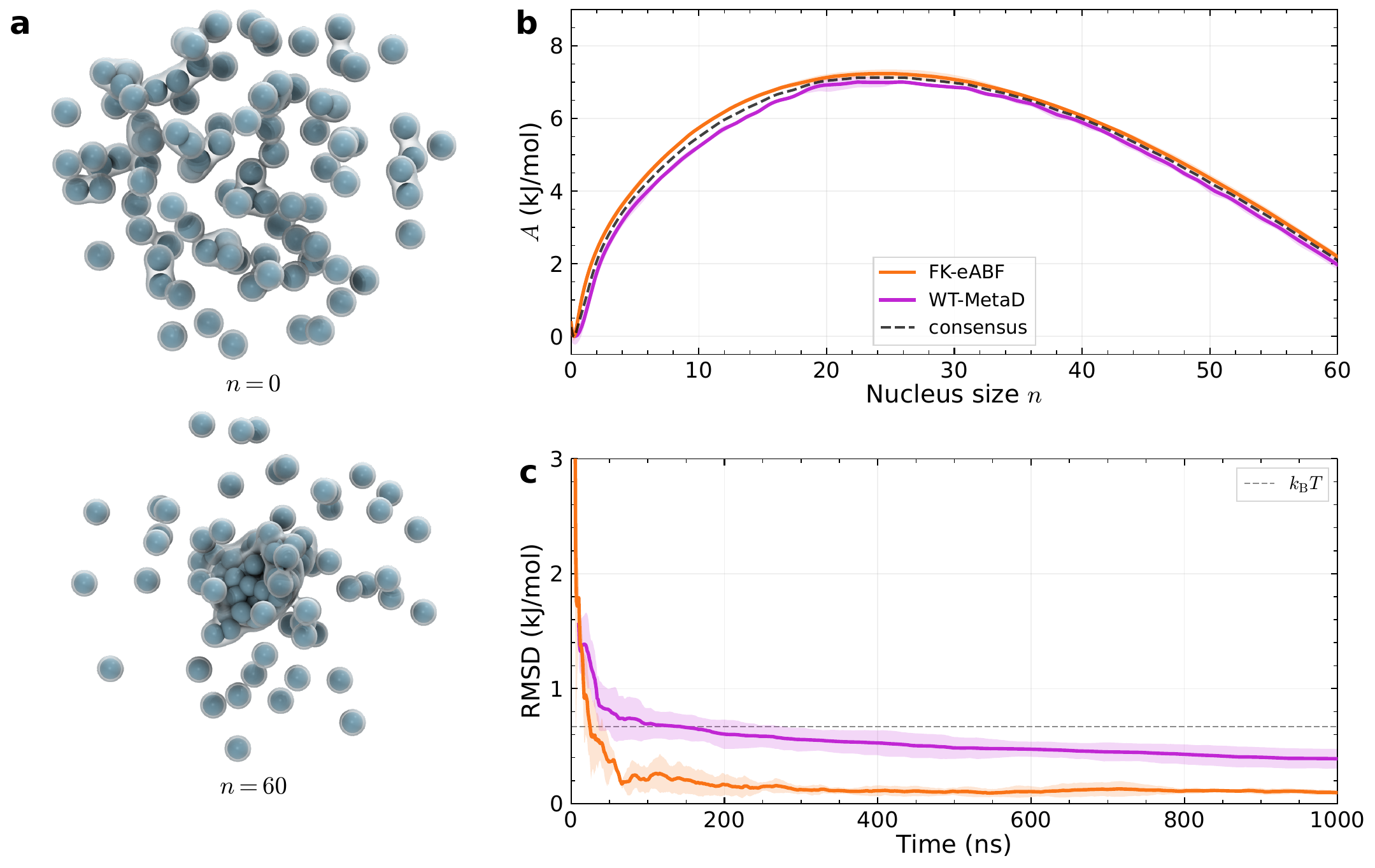}
\caption{\textbf{Homogeneous nucleation of argon.} (a) Configurations at nucleus size $n=0$ and $n=60$. (b) Free energy along $n$ at 1~$\mu$s from FK-eABF and WT-MetaD (200~ns chunks\cite{bal2021nucleation}), each profile set to zero at its vapor minimum, and their consensus, the probability-space mean of all six profiles. (c) RMSD over $0\le n\le60$ from the consensus for the running estimates of both methods. Lines show the mean over three replicas, bands one standard deviation and the dashed line in (c) $k_{\rm B}T$.}
\label{fig:nucleation}
\end{figure*}

\paragraph{\textbf{Nucleation of argon droplets.}}
We followed the nucleation of argon droplets in the vapor using the number of liquid-like atoms, $n$, as a measure of nucleus size (\figref{fig:nucleation}a). For each atom, a smooth switching function centered near five neighbors acts on the number of neighbors within about 5~\AA{}. Summing over atoms gives $n$. Long metadynamics calculations provide a reference for the free-energy profile from subcritical clusters to droplets larger than the critical nucleus.\cite{bal2021nucleation} With the vapor minimum set to zero, both methods locate a broad barrier at $n^*\approx24$--26 (\figref{fig:nucleation}b). FK-eABF gives a barrier height of $7.3\pm0.2$~kJ\,mol$^{-1}$ and WT-MetaD $7.1\pm0.2$~kJ\,mol$^{-1}$ (mean $\pm$ standard deviation over three replicas). For WT-MetaD we followed Bal's procedure,\cite{bal2021nucleation} reweighting each 200~ns chunk separately with $c(t)$. Beyond the critical nucleus, both profiles fall to about 2~kJ\,mol$^{-1}$ at $n=60$.

The consensus of all six final profiles served as an internal reference for convergence (dashed curve in \figref{fig:nucleation}b). For each method, the running estimate at time $t$ uses all data collected up to $t$. The mean RMSD from the consensus stayed below $k_{\rm B}T$ (0.67~kJ\,mol$^{-1}$) from 25~ns for FK-eABF and 143~ns for WT-MetaD (\figref{fig:nucleation}c), a nearly sixfold difference in simulation time. With Bal's analysis, the first WT-MetaD estimate becomes available after one complete chunk, at 200~ns, and already meets the criterion (Figure~S4).

\begin{figure*}[!ht]
\centering
\includegraphics[width=\textwidth]{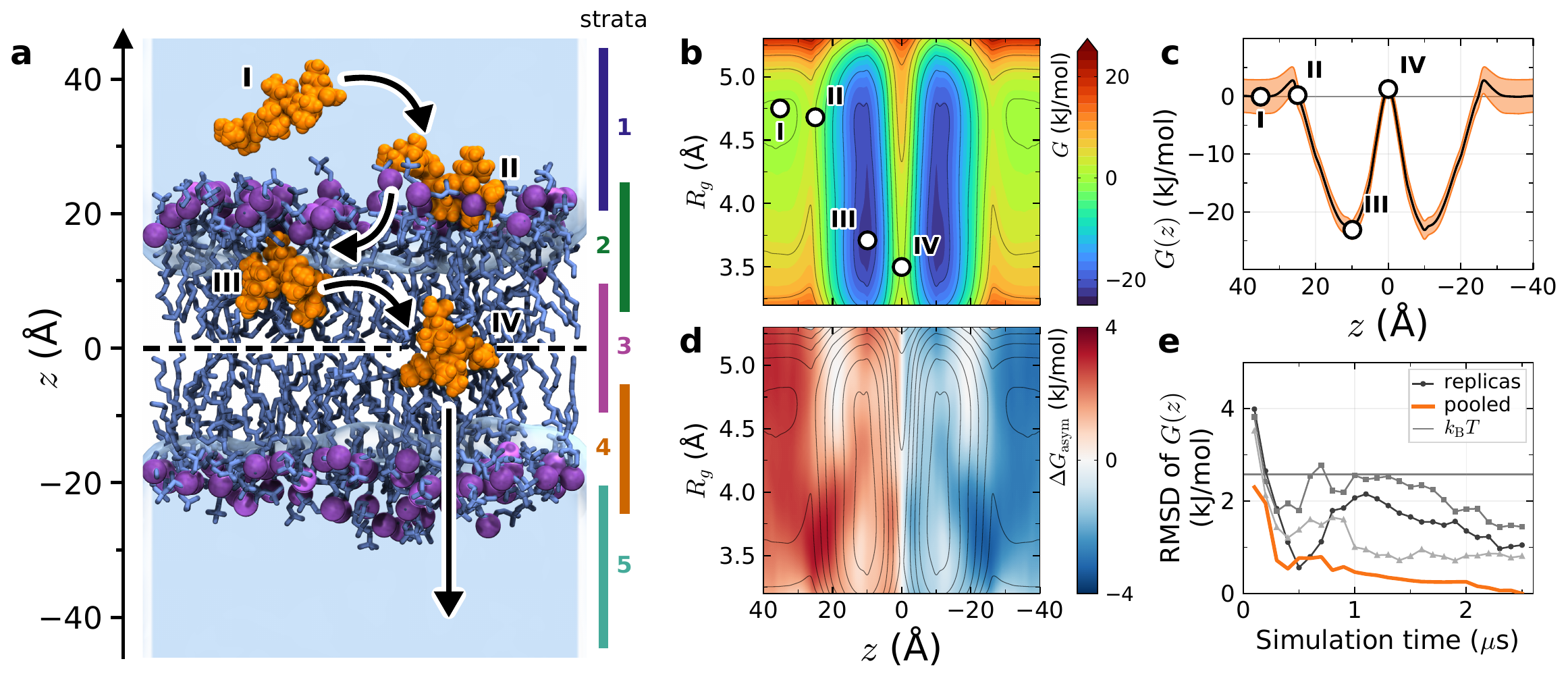}
\caption{\textbf{Permeation of Leu$_5$ across a POPC bilayer.} (a) Snapshots of the peptide at four insertion depths, $z=+35$, $+25$, $+10$ and 0~\AA{} (states I to IV); arrows show the path across the bilayer. Colored bars on the right mark the five strata. (b) Free energy as a function of insertion depth $z$ and backbone radius of gyration $R_g$, from all fifteen simulations, symmetrized about the midplane and set to zero in bulk water. White circles mark states I to IV. (c) Free-energy profile $G(z)$, obtained from (b) by integrating over $R_g$; the orange band shows the uncertainty in $G(z)$. (d) Asymmetry of the free-energy surface from all fifteen simulations without symmetrizing, $\Delta G_{\rm asym}(z,R_g)=[G(z,R_g)-G(-z,R_g)]/2$. Contours are those of (b). (e) RMSD between $G(z)$ computed from the simulations up to time $t$ and the final $G(z)$, for each replica (grey) and for all fifteen simulations (orange). The horizontal line marks $k_{\rm B}T$.}
\label{fig:perm}
\end{figure*}

\paragraph{\textbf{Permeation of a pentapeptide across a lipid bilayer.}} We tested FK-eABF on a system in which the shape of the molecule depends on its surroundings, namely a pentaleucine (Leu$_5$) with uncharged termini permeating through a 1-palmitoyl-2-oleoyl-\textit{sn}-glycero-3-phosphocholine (POPC) bilayer. The first of the two CVs is the insertion depth, $z$, the signed distance from the midplane of the bilayer to the center of mass of the peptide, measured along the normal to the bilayer (vertical axis in \figref{fig:perm}a). The second CV is the radius of gyration of the peptide backbone, $R_g$, which measures how compact the peptide is. The full range of $z$ is divided into five overlapping strata, and the peptide samples one stratum in each simulation (see colored bars on the right of \figref{fig:perm}a). We ran three independent, 2.5-$\mu$s simulations in each of the five strata (fifteen simulations, amounting to 37.5~$\mu$s in total) and grouped them into three replicas, each made of five simulations, one per stratum, so that each replica covers the full range of $z$. The two leaflets of the bilayer have the same lipid composition, so the equilibrium free energy should be equal at $z$ and $-z$. We, therefore, symmetrized the force kernels, combining those at each point $(z,R_g)$ with those at its mirror point $(-z,R_g)$ and reversing the sign of the force along $z$, and used the symmetrized kernels of all fifteen simulations to construct the free-energy surface $G(z,R_g)$, with the free energy set to zero in bulk water (\figref{fig:perm}b and Section~S1.9).

We obtained the one-dimensional permeation profile by marginalizing the two-dimensional free-energy surface over $R_g$,
\begin{equation}
G(z)=-k_{\rm B}T\ln\int\exp[-G(z,R_g)/k_{\rm B}T]\,{\rm d}R_g
\label{eq:leu5-marginal}
\end{equation}
and set $G(z)$ to zero in bulk water (\figref{fig:perm}c). As the peptide moves into the membrane from bulk water (state I, $z=35$~\AA), the free energy first rises over a small barrier of $2.8\pm2.3$~kJ\,mol$^{-1}$ at $|z|=26$~\AA{} near the lipid headgroups (state II, $z=25$~\AA) (\figref{fig:perm}c). The profile then falls to two minima, one on each side of the midplane, at $|z|=10$~\AA{} (state III), where the free energy is $-23.1\pm1.6$~kJ\,mol$^{-1}$ (\figref{fig:perm}b,c). From the minima, the profile rises by 24.4~kJ\,mol$^{-1}$ to a barrier at the midplane (state IV), which is 1.3~kJ\,mol$^{-1}$ above bulk water (\figref{fig:perm}c; profiles from each replica in Figure~S6d). Along the same path, the $R_g$ with the lowest free energy at each depth stays at 4.7~\AA{} from bulk water (state I) through the headgroups (state II), then drops to 3.7~\AA{} at the minima (state III) and 3.5~\AA{} at the midplane (state IV) (\figref{fig:perm}b).

In the absence of an independent reference calculation for this system, we checked the internal consistency of the free-energy surface using its expected symmetry about the bilayer midplane. For this purpose, we reconstructed the surface from all fifteen simulations without symmetrizing the force kernels. \figref{fig:perm}d maps the asymmetry of this unsymmetrized surface: half the difference between the free energy at each point $(z,R_g)$ and at its mirror point $(-z,R_g)$. The root-mean-square asymmetry over all points is 2.0~kJ\,mol$^{-1}$, small compared with the 23~kJ\,mol$^{-1}$ depth of the free-energy minima; the two halves of the free-energy surface agree and the calculation is internally consistent. We estimated the uncertainty in $G(z)$, shown as the orange band in \figref{fig:perm}c, from two sources, namely (i) the asymmetry of the profile computed without symmetrizing the force kernels, and (ii) the differences among the profiles from the three replicas (Section~S1.9).

We considered the permeation free-energy profile $G(z)$ converged once its RMSD from the final profile obtained by pooling all fifteen simulations remained below $k_{\rm B}T$ (2.6~kJ\,mol$^{-1}$ at 310~K). The pooled profile met this criterion at the first evaluation, after 100~ns per simulation (1.5~$\mu$s in aggregate), and the individual replica profiles after 200 to 800~ns per simulation (\figref{fig:perm}e). At 2.5~$\mu$s per simulation, the RMSDs of the three replica profiles from the final pooled profile ranged from 0.8 to 1.4~kJ\,mol$^{-1}$.

\begin{figure*}[!ht]
\centering
\includegraphics[width=\textwidth]{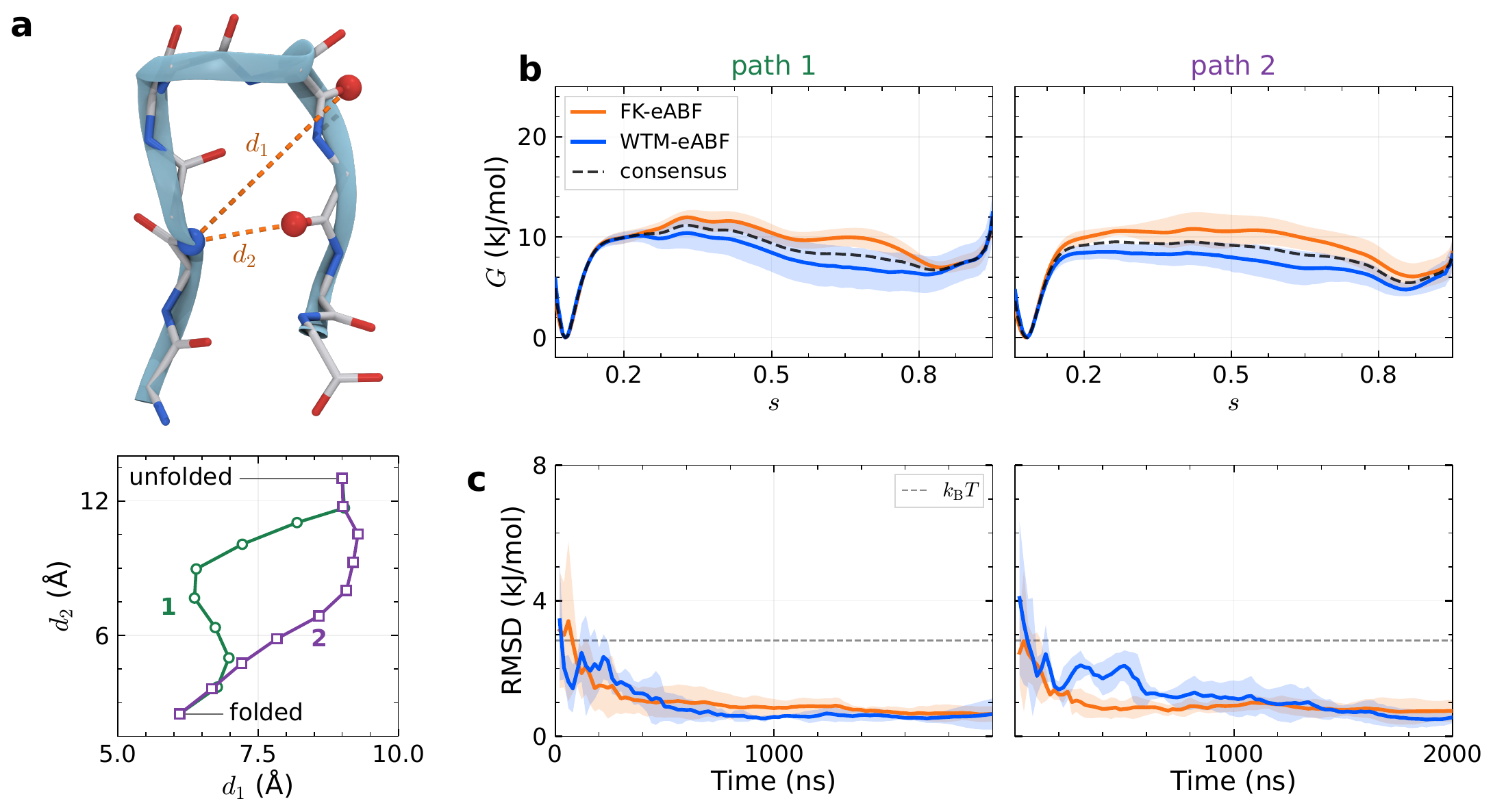}
\caption{\textbf{Folding of chignolin along two path CVs.} (a) Folded chignolin with the backbone distances $d_1$ (Asp3 N--Gly7 O) and $d_2$ (Asp3 N--Thr8 O), dashed, and the nodes of the two paths in the $(d_1, d_2)$ plane. (b) Free energy along $s$ for each path from FK-eABF and WTM-eABF at 2~$\mu$s, set to zero at the folded minimum, and their consensus, the probability-space mean of all six profiles. (c) RMSD from the consensus for the running estimates of both methods. Lines show the probability-space mean (b) and the mean (c) over three replicas, bands one standard deviation and the dashed line in (c) $k_{\rm B}T$.}
\label{fig:chignolin}
\end{figure*}

\paragraph{\textbf{Folding of chignolin.}}
The ten-residue $\beta$-hairpin chignolin\cite{honda2004chignolin} folds reversibly in water and is a common test for enhanced-sampling methods.\cite{harada2011exploring,oshima2019replica,chen2021overcoming,megias2025iterative} We used the two folding paths of Talmazan et al.,\cite{talmazan2026adaptive} obtained with the path-committor-consistent artificial neural network approach\cite{megias2025iterative} in the plane of two backbone hydrogen-bond distances, $d_1$ (Asp3 N--Gly7 O) and $d_2$ (Asp3 N--Thr8 O) (\figref{fig:chignolin}a). Along path~1, $d_2$ opens first while $d_1$ stays near its folded value, whereas along path~2 both open from the start and $d_1$ reaches its unfolded value by the middle of the path. For each pathway, the arithmetic path CVs\cite{branduardi2007from} describe progress $s$ from 0 (folded) to 1 (unfolded) and departure $z$ from the path. The latter is a smooth minimum of the squared distances to the path nodes. A tube restraint of constant width on $z$, the same for both methods, keeps sampling within the channel of each path (Section~S1.10), so each profile is the path-projected free energy of this restricted ensemble.

For each path, we ran three 2~$\mu$s replicas with FK-eABF and three with WTM-eABF. The probability-space mean of the six final profiles defined the internal reference for that path. Along both paths, the folded minimum near $s=0.08$ and a shallower unfolded minimum near $s=0.85$ are separated by a broad barrier (\figref{fig:chignolin}b). With the folded minimum set to zero, FK-eABF gives unfolded-minus-folded differences of $7.0\pm0.6$ and $6.1\pm1.3$~kJ\,mol$^{-1}$ along paths~1 and 2, and WTM-eABF $6.2\pm1.8$ and $4.7\pm0.7$~kJ\,mol$^{-1}$. The barriers are $12.0\pm0.7$ and $11.4\pm1.3$~kJ\,mol$^{-1}$ for FK-eABF and $10.7\pm1.0$ and $8.7\pm0.9$~kJ\,mol$^{-1}$ for WTM-eABF (means $\pm$ standard deviations over replicas; \figref{fig:chignolin}b). Along path~1, the mean RMSD from the consensus (\figref{fig:chignolin}c) stayed below $k_{\rm B}T$ (2.8~kJ\,mol$^{-1}$ at 340~K) from 80~ns for FK-eABF and 40~ns for WTM-eABF. Along path~2, the corresponding times were 20 and 60~ns. At 2~$\mu$s the mean RMSDs ranged from 0.6 to 0.8~kJ\,mol$^{-1}$.

\section{Discussion}

\paragraph{\textbf{\revision{Dimensionality and marginal accuracy.}}}
The one-dimensional profiles in \figref{fig:synthetic}b retained nearly the same accuracy as the dimension of the fitted surface increased. A complementary test held the four six-dimensional fits fixed and varied the number of coordinates retained (Figure~S9c). On the full quadrature grid, the mean RMS error fell from 1.48~kJ\,mol$^{-1}$ for the full surface to 0.44 for the 20 three-coordinate marginals and 0.30 for the six one-dimensional profiles. For alanine tripeptide, a narrow range of $\boldsymbol\psi$ can account for most of the Boltzmann weight at a given $\boldsymbol\phi$. Accurate relative weights in this range can thus suffice for a reliable marginal even when the fit is less accurate in high-free-energy regions.

Biasing the three $\phi$ angles suffices to recover their free-energy landscape. Biasing all six angles also resolves how that landscape depends on $\boldsymbol\psi$ and allows us to check the relative populations of all eight $\boldsymbol\psi$ basins against separate simulations. The three- and six-dimensional benchmarks used different spring constants, kernel widths and exploration strengths. We therefore measured memory use and computational cost per step in a separate series of simulations, varying the number of biased dihedrals from one to six at fixed FK-eABF settings (\figref{fig:scaling} and Section~S3.1).

\paragraph{\textbf{Force kernels across different coordinates.}}
In both ibuprofen hydration and Leu$_5$ permeation, the joint free energy reveals how a solute changes conformation with its surroundings. For ibuprofen, the preferred carboxyl torsion changes by $180^\circ$ as the solute is decoupled from water (\figref{fig:elambda}b). Storing the Hamiltonian derivative alongside the torsional spring force allows the bias to follow this shift in conformer populations along the alchemical path. The torsional profiles at the two ends of the path test this conformational sampling, while the hydration free energy tests the integrated result. For Leu$_5$, the preferred backbone radius of gyration decreases between the lipid headgroups and the bilayer midplane (\figref{fig:perm}b). By pooling the kernels from different depths before integration we could follow this change across the boundaries of the strata and recover the profile along $z$ from the same data. The symmetry of the bilayer provides an internal check on the surface before symmetrization (\figref{fig:perm}d).

Argon nucleation and chignolin folding illustrate two ways to describe a collective rearrangement with a single CV. Counting liquid-like atoms lets us follow a droplet through its critical size regardless of which atoms enter or leave it (\figref{fig:nucleation}a,b). For chignolin, the order in which two backbone hydrogen bonds open distinguishes the two pathways. By biasing progress along each path separately, FK-eABF resolves the folded and unfolded minima and the barrier between them in each channel (\figref{fig:chignolin}a,b).

\paragraph{\textbf{Practical considerations.}}
The kernel widths set the resolution of the bias. In the synthetic test, merging at the default threshold reduced the number of kernels by a factor of 15 relative to a threshold four times smaller, at an 8\% increase in systematic force error in two dimensions (Figure~S8). Once the CVs are known, the work of summing the kernel contributions is independent of the number of atoms. The underlying MD step is particularly inexpensive for the 42-atom alanine tripeptide in vacuum. For the same number of biased CVs and comparable neighbor-list lengths, we therefore expect the bias to account for a smaller fraction of each step in more costly simulations, such as peptide permeation through a solvated bilayer. The PLUMED implementation supports up to eight simultaneous CVs, and we tested up to six. Section~S1 lists the settings for each system, and our earlier work gives guidance on $\sigma_0$, $\sigma_{\rm min}$ and $\gamma$.\cite{kang2026force}
The bias accelerates motion along the selected coordinates. When slow relaxation orthogonal to them limits sampling, future work could combine FK-eABF with boost potentials and reweighting,\cite{chen2021overcoming,hulm2022} replica exchange across temperatures or biases,\cite{fu2019,rizzi2023oneopes} or multiple walkers.\cite{minoukadeh2010,comer2014}

\section{Conclusions}

By evaluating the bias directly from neighboring kernels, FK-eABF extends the joint mean-force estimate of eABF beyond the practical three-CV limit imposed by the original bias grid. Adding a CV increases sampling requirements and computational cost without incurring the exponential memory growth of a Cartesian grid. For alanine tripeptide, FK-eABF used 1.0~GB more memory after 250~ns to bias six dihedrals instead of one. The corresponding six-dimensional WTM-eABF grids alone would require 295~GB even with coarse bins. 

For the synthetic model, maintaining the same local mean-force precision would require roughly three times as many independent samples per added CV under the assumed $n^{-1/2}$ scaling. The accuracy of the one-dimensional free-energy marginals was much less sensitive to dimensionality. At a fixed sample size of $3\times10^6$, the mean RMS error of the fitted free-energy surface increased from 0.45 to 1.48~kJ\,mol$^{-1}$ between two and six dimensions, while that of the one-dimensional marginals remained between 0.28 and 0.33~kJ\,mol$^{-1}$. From the six-dimensional surface of alanine tripeptide we recovered the $\boldsymbol\phi$ landscape with an RMSD below $k_{\rm B}T$ relative to separate three-dimensional simulations. The relative free energies of the eight $\boldsymbol\psi$ basins agreed within 0.4~kJ\,mol$^{-1}$. 

FK-eABF reached the respective convergence criteria in less simulation time than WT-MetaD for argon nucleation and WTM-e/$\lambda$ABF for ibuprofen hydration. For chignolin, FK-eABF reached the criterion first along one path and WTM-eABF along the other. The kernel representation also accommodates a spring-free alchemical coordinate alongside a geometrical one. Biasing these coordinates jointly gave an ibuprofen hydration free energy within $k_{\rm B}T$ of experiment and revealed how the preferred carboxyl torsion changes upon decoupling the solute from water. For Leu$_5$ permeation through a lipid bilayer, pooling kernels from separate replicas and strata yielded both the permeation free-energy profile and the dependence of peptide compactness on insertion depth. 

Such coupling between conformation and environment is also relevant to protein--ligand association. One approach to computing the standard binding free energy of a protein--ligand complex samples seven coordinates in separate one-dimensional calculations.\cite{gumbart2013standard,fu2017,fu2022} Biasing selected coordinates jointly could reveal how the preferred orientation and conformation of a ligand change as it approaches its binding site. With the bias grid removed, the choice of which CVs to bias jointly can now be guided by the correlations one wishes to resolve and the additional sampling and computational cost of resolving them.

\section*{Acknowledgements}
C.C. acknowledges the European Research Council (project 101097272 ``MilliInMicro''). C.E.F. and C.K.H. acknowledge support from the National Science Foundation under Grant No. CBET-2347712. M.Z. was supported as part of the Center for the Science of Synthesis Across Scales (CSSAS), an Energy Frontier Research Center funded by the U.S. Department of Energy, Office of Science, Basic Energy Sciences, under Award Number DE-SC0019288.
C.K., A.S., C.E.F., C.K.H., and J.P. acknowledge the computing resources provided by North Carolina State University High Performance Computing Shared Core Research Facility (RRID:SCR\_022168).

\section*{Supporting information}
Simulation details for every system, namely force fields, simulation engines and protocols, collective-variable definitions, and the PLUMED (GROMACS) and Colvars (NAMD) settings of FK-eABF and of the reference methods (WT-MetaD, OPES and WTM-eABF, and WTM-e/$\lambda$ABF for ibuprofen). Properties of the force-kernel estimator on a synthetic problem, memory and cost with the number of CVs, Figures~S1--S10 and Tables~S1 and S2.

\begin{samepage}
\section*{Data and Software Availability}
FK-eABF has been submitted for inclusion in both PLUMED and Colvars. The source code for both implementations is also available at \url{https://github.com/chrisalkang/fk-eabf}, together with the standalone free-energy integration tool \texttt{czar\_integrate}, documentation and examples. Simulation input files for all systems reported in this work are available at \url{https://github.com/chrisalkang/FK-eABF_applications_inputs}.

\end{samepage}

\printbibliography

\end{document}